\documentclass[10pt,journal,compsoc]{IEEEtran}

\usepackage{amsmath,amssymb,bm}      
\usepackage{graphicx}                
\usepackage{subcaption}
\usepackage{algorithm}               
\usepackage{algpseudocode}           
\usepackage{multirow}

\usepackage{url}
\usepackage[hidelinks]{hyperref}
\usepackage{orcidlink}
\hypersetup{
  colorlinks = true,
  citecolor  = blue,     
  linkcolor  = black,    
  urlcolor   = blue      
}
\counterwithout{equation}{section}
\providecommand{\tightlist}{\setlength{\itemsep}{0pt}\setlength{\parskip}{0pt}}

\begin{document}

\title{ScaleUWB: Ultra-Wideband Localization via Incremental Anchor Self-Calibration}

\newif\ifblind
\blindfalse   

\ifblind
  \author{Anonymous Author(s)}
\else
  \author{Zuoya Liu\orcidlink{0000-0002-9407-5008},~
          Harri Kaartinen\orcidlink{0000-0002-4796-3942},~
          Antero Kukko\orcidlink{0000-0002-3841-6533},~
          Juha Hyypp\"a\orcidlink{0000-0001-5360-4017} ~and~
          Ruizhi Chen\orcidlink{0009-0009-9377-5051}%
    \thanks
    {Z. Liu, H. Kaartinen, A. Kukko, and J. Hyypp\"a are with the Department of Remote Sensing and Photogrammetry, Finnish Geospatial Research Institute FGI, Espoo, Finland. A. Kukko and J. Hyypp\"a are also with the Department of Built Environment, School of Engineering, Aalto University, Espoo, Finland.\\
    R. Chen is with the School of Data Science and School of Artificial Intelligence, The Chinese University of Hong Kong, Shenzhen, China.\\
    Corresponding author: Zuoya Liu (e-mail: zuoya.liu@nls.fi).}%
  }
\fi
            
\markboth{IEEE Transactions on ...,~Vol.~XX, No.~X, Month~Year}%
{Shell \MakeLowercase{\textit{et al.}}: ScaleUWB}

\maketitle

\begin{abstract}
Accurate anchor positions are critical for ultra-wideband (UWB) localization, yet measuring them is time-consuming and becomes impractical in the real world once the network range exceeds the coverage of surveying tools such as a total station. In this work, we present ScaleUWB, a scalable UWB localization framework that autonomously expands and calibrates its anchor network through incremental anchor discovery and online calibration without requiring surveyed anchor coordinates or auxiliary sensors. ScaleUWB consists of three parts: (1) an efficient time-division signal schedule that discovers anchors and localizes the tag within a bounded, low-power communication budget; (2) a self-expanding anchor self-calibration that incrementally grows the network from inter-device distance measurements and reliably integrates newly discovered anchors using cross-validation gating and Huber-robust filtering while suppressing error propagation; and (3) a staged self-calibration that jointly removes the per-anchor range bias and residual coordinate errors of the anchor network. To verify the performance of the presented ScaleUWB, we conducted experiments in a real-world forest, using backpack LiDAR-SLAM trajectories as a high-precision reference. Experimental results show that the ScaleUWB can achieve a median localization accuracy and a root-mean-square error (RMSE) of approximately 15.4 cm and 19.3 cm, respectively, demonstrating accurate, infrastructure-free UWB localization at scale.
\end{abstract}


\section{Introduction}\label{sec:intro}
Ultra-Wideband (UWB) technology has emerged as a key enabler for high-precision real-time localization in both indoor and outdoor environments, including large-scale factories, seaports, exhibition halls, construction sites and forests, due to its centimeter-level ranging accuracy under line-of-sight conditions, millisecond-level transmission speed between devices and low system costs \cite{diezgonzalez2024, ridolfi2022}. It is applicable to various scenarios, such as pedestrian navigation indoors \cite{huang2023}, robotic positioning \cite{ferreroguillen2025} and target tracking indoors and outdoors \cite{paszek}, and tree mapping in forests \cite{liu2025}. However, similar to Global Navigation Satellite Systems (GNSS), in order to fully utilize the localization potential (decimeter-level or even centimeter-level accuracy) of the UWB, each UWB anchor, alternatively known as reference point or beacon, in the network needs to be accurately positioned in advance using dedicated instruments such as a total station \cite{monica2015}. Similar to GNSS systems, these fixed anchors form the foundation of the localization system, providing a stable spatial reference benchmark for the position measurement of UWB tags \cite{sahinoglu2008}.

One main challenge of UWB localization lies in the fact that it can take several hours to precisely survey all the anchor positions even at medium-scale sites, depending on the number of placed anchors and environmental complexity, imposing significant deployment overhead and thus limiting the adoption of UWB in scenarios requiring rapid setup, such as large-scale scenes and even small areas such as forest environments where non-line-of-sight conditions always appear. In addition to the localization accuracy that we always focus on, deployment efficiency is another important factor for UWB localization \cite{shi2019}. While UWBs all equipped with high-precision GPS receivers help to accelerate the deployment \cite{johnson2011}, it is costly and ineffective in indoor and GNSS-denied environments.

To overcome this challenge and eliminate manual surveying of unknown anchor positions, self-calibration methods have been explored widely in recent decades. The multidimensional scaling (MDS) approach calculates anchor positions from inter-anchor range observation alone \cite{shang2003,shang_mds}, but its accuracy degrades with anchor density and network shape, and it requires a near-complete distance matrix, which is difficult to obtain for peripheral anchors in large-scale scenarios. More recently, simultaneous localization and mapping (SLAM) techniques have been widely applied to jointly and continuously estimate the mobile trajectories of tags and anchor positions. They can be classified according to whether additional measurements are required: Sensor-fusion SLAM (SF-SLAM) \cite{hamesse2024,nguyen2025cc} enables high-precision trajectory estimation, which fuses LiDAR-Inertial or visual sensors and thus can serve as a mobile surveyor for anchor positions. One main issue of the SF-SLAM is the trajectory drift that will intensify over long runs, enlarging the error of anchors far from starting point. Range-only SLAM (RO-SLAM) \cite{djugash,potorti2019,wang2021} uses only tag-anchor and anchor-anchor range data, and is therefore drift-free. However, anchor positions are unevenly distributed at the initialization stage, making it difficult to integrate into common Gaussian filters such as an extended Kalman filter (EKF) \cite{potorti2019}. Particle filter (PF) can represent uniform distribution \cite{wang2021}, but requires huge computation amount, high memory cost and slow convergence.

In this work, we propose ScaleUWB that implements a range-only UWB self-calibration method that discovers and integrates unknown anchors online, using only inter-node distance measurements during deployment without the need for additional sensors, such as LiDAR and IMU, making it easy and efficient to implement in unknown environments. As mentioned earlier, classical RO-SLAM approaches integrate all UWB distance measurements (tag-anchor and anchor-anchor) as equivalent inputs to a probabilistic filter at the initialization stage. Consequently, the EKF-based method suffers from the non-Gaussian distribution of anchor positions, and the PF-based methods are faced with slow convergence. In contrast, ScaleUWB performs the initialization process by searching for three UWB anchors randomly to form a triangle. Their relative positions are then estimated based on the observed range between them, fundamentally eliminating the ring ambiguity at the initialization stage and speeding up the initialization process. Subsequently, the tag moves within the site to search for other unknown anchors and meanwhile register them to the known network through the ScaleUWB framework, and then locates itself simultaneously based on the measured distance between itself and known anchors. No additional sensors, such as commonly used LiDAR and IMU, are required at both initialization and localization stages for ScaleUWB, making it easy and efficient to implement in unknown environments. 
In summary, the main contributions of this work are listed as follows:
\begin{itemize}
 \item An efficient time-division signal schedule that discovers unknown UWB anchors and localizes the tag within a bounded and low-power communication environment. 
 \item A fully automated framework for self-expanding anchor localization, which incrementally expands an anchor network from inter-device ranges and reliably integrates each newly discovered anchor using cross-validation gating and Huber-robust filtering while suppressing error propagation. 
 \item Real-world implementation and validation that achieves decimeter-level ($\approx$15 cm) localization accuracy under a forest canopy using high-precision backpack LiDAR-SLAM trajectories as reference. 
\end{itemize}

The remainder of this paper is organized as follows. Section II reviews related work on the online calibration of UWB anchors and summarizes the main research gaps. Section III presents ScaleUWB, the proposed self-expanding localization framework, and Section IV describes the staged self-calibration used to further improve localization accuracy. Section V reports the experimental setup, results, and analysis. Finally, Section VI concludes the paper and discusses future work.

\section{Related Work}\label{sec:related}
The approaches for the online calibration of UWB anchors in existing literature can be categorized into four main categories: 1) multidimensional scaling; 2) sensor-fusion SLAM; 3) range-only SLAM; 4) sensor-aided calibration.

\subsection{\textit{Multidimensional Scaling}}
In terms of the MDS approach, a dissimilarity matrix or Euclidean space is first constructed based on the anchor-anchor distances \cite{shang2003,shang_mds}, and then, the local coordinates of all unknown anchors are computed by converting the spatial vectors of higher dimension into arbitrary ones of lower dimension using dimensionality reduction technique \cite{cui2016}. The MDS-based method is simple and convenient, whose estimation accuracy, however, varies with anchor densities and distributions or network shape. Therefore, the exact diversity matrix involving almost all unknown anchors needs to be known before positioning, making it difficult to implement in real-world scenarios.

A centralized MDS approach was presented in \cite{difranco2018},  in which the MDS minimization problem was reformulated directly to take into account known anchor positions. As a result, the estimated anchor positions can be aligned with known ones directly in the minimization process. However, this approach was tested only through simulation on a small number of anchors. A small number of known anchors with accurate positions are needed to correctly implement some lightweight MDS approaches. For example, Corbalán et al. \cite{corbalan2023} proposed a weighted MDS solver to rapidly estimate large numbers of unknown anchors in a large-scale deployment with four known anchors as a prior condition. 

\subsection{\textit{Sensor-Fusion SLAM}}
Recent advances in SF-SLAM present a dynamic landscape and innovation, and SLAM systems have been increasingly used across applications in industries, including monitoring, mapping, localization and tracking. The fusion of multi-source sensor data, especially the LiDAR and inertial data \cite{hamesse2024, nguyen2025cc}, defines the current state of the art, making it one of the most commonly used methods for real-time and large-scale mapping in various environments over the past decade \cite{nguyen2023slict,yuan2025} . 

SF-SLAM can jointly estimate the trajectories of the tags and the positions of anchors by tightly or loosely integrating the observed UWB range with LiDAR and inertial data. Hamesse et al. \cite{hamesse2024} presented a portable SF-SLAM calibration method to localize UWB anchors based on the high-precision trajectory of three tags calculated from the LiDAR and inertial measurement unit (IMU) data, and UWB measurements relating the tags and all the anchors.  Nguyen et al. \cite{nguyen2025cc} presented a similar portable SF-SLAM calibration framework for 3D UWB anchor position estimation by fusing a high-precision SLAM trajectory and a factor graph-based backend optimizer that fuses the SLAM trajectory and UWB distance measurements and processes the range biases. Similar to other LiDAR-inertial SLAM techniques, trajectory drift will increase during long-term operation, leading to larger position errors of UWB anchors. Therefore, one of the key points is to complete the calibration in a short time and to cover all the UWB anchors as soon as possible, which is a challenge for large-scale sites.

\subsection{\textit{Range-Only SLAM}}
RO-SLAM jointly estimates the kinematic trajectory of the mobile tag and the anchors based on the range observations of tag-anchor and anchor-anchor \cite{djugash,wang2021}. The prior locations of all the anchors in the sites are unknown. In order to construct anchor network and position tag, anchor locations need to be firstly initialized, which is vital for the RO-SLAM. Overall, there are two types of initialization methods, namely delayed \cite{menegatti} or undelayed initialization \cite{caballero}. For the delayed initialization, several observation points with known locations are required to estimate the anchor locations through trilateration. However, if only range observations are available in the initialization process, obtaining the locations of these observation points would fall into a chicken-or-egg problem since it depends on the anchor locations. Undelayed initialization is able to solve this problem by implementing a filter, such as an EKF~\cite{potorti2019} or a PF~\cite{wang2021}, at the first step to incorporate the anchor locations in the initialization process. The EKF-based method may fail due to the non-Gaussian likelihood distribution of the anchor positions during initialization. Besides, there are many hypotheses related to tag and anchor locations included in the filter, leading to larger computational load \cite{potorti2019}. PF-based initialization is able to overcome the challenge in the uneven distribution of the anchor positions in the initialization process and implement the initialization efficiently by using a proper likelihood model, as demonstrated in \cite{wang2021}. However, it suffers from high computational and memory overhead depending heavily on the number of the particles used, as well as slow convergence. In severe cases, anchor positions would stabilize only after the tag has traveled a certain distance of the trajectory, typically in meters or even tens of meters. 

\subsection{\textit{Sensor-Aided Calibration}}
An IMU sensor consisting of a 3-axis accelerometer and a 3-axis gyroscope can precisely estimate the trajectories of mobile targets in a short period of time after system setup \cite{kuang2023,yi}. The obtained positions can then be used as a constraint to derive a reliable initial estimate of the unknown anchor positions, as demonstrated in \cite{shi2019}. As a result, the UWB tag integrated with an IMU sensor can move freely in the environment to explore for and calibrate unknown anchors. However, the accuracy and operable scope of such system might be restricted by the cumulative error of the IMU data \cite{unsal2012}. 

Visual-Inertial Odometry (VIO) \cite{delama2025,hu2024} is another approach to the initialization of unknown anchors. Compared with SF-SLAM techniques using LiDAR and inertial data, VIO is simpler to use and is more computationally efficient. Compared with LiDAR-inertial-based SLAM, a major issue faced by the VIO is the bias drift of the inertial sensor over long runs for a lack of loop closure. Additionally, VIO relies heavily on visual texture and stable illumination, which consequently may fail in feature-poor environments \cite{scaramuzza2011}. Using an Intel RealSense D455 camera sensor integrated with an object detection algorithm, Hu et al. \cite{hu2024} identified and located unknown UWB anchors and marked these anchors with the same special pattern.

\section{ScaleUWB: Self-Expanding Localization}

\subsection{Problem Definition}

ScaleUWB estimates an anchor network and a tag trajectory for the shared positioning objective using UWB distance measurements alone. A set of static anchors is placed at unknown positions in a GNSS-denied environment, such as a forest in this study, and a single mobile tag is carried by an operator walking through the area. Two types of measurements, namely high-precision anchor-anchor and noisier tag-anchor distance measurements, are collected by the mobile tag. The objective is to estimate the anchor network and locate the tag at the same time without any prior information.

\begin{equation}
  \Theta = \big(\, \{\mathbf{p}_i\}_{i\in\mathcal{A}},\;
                   \{\mathbf{x}_k\}_{k\in\mathcal{K}},\;
                   \{b_i\}_{i\in\mathcal{A}} \,\big),
  \label{eq:state}
\end{equation}
where $\mathcal{A}=\{1,\dots,N\}$ indexes the anchor, $\mathcal{K}$ is the time $k$ at which the tag is located, and $b_i$ is the bias in the distance measurement between the mobile tag and the $i$-th anchor. To simplify the problem, we assume that the anchor position $\mathbf{p}_i$ and tag state $\mathbf{x}_k$ lie in the same plane as the ground level.

UWB data yield two classes of distance measurements of different qualities. An anchor-to-anchor (A-row) distance between the $i$-th and $j$-th anchors is \(d^{\mathrm{A}}_{ij}=\lVert\mathbf{p}_i-\mathbf{p}_j\rVert+\varepsilon^{\mathrm{A}}_{ij}\), with \(\varepsilon^{\mathrm{A}}_{ij}\sim\mathcal{N}(0,\sigma_{\mathrm{A}}^2)\) and \(\sigma_{\mathrm{A}}\!\approx\!5\,\text{cm}\), whereas a tag-to-anchor (T-row) distance carries an extra bias term, \(d^{\mathrm{T}}_{k,i}=\lVert\mathbf{x}_k \mathbf{p}_i\rVert+b_i+\varepsilon^{\mathrm{T}}_{k,i}\), with \(\varepsilon^{\mathrm{T}}_{k,i}\sim\mathcal{N}(0,\sigma_{\mathrm{T}}^2)\) and \(\sigma_{\mathrm{T}}\!\approx\!20\,\text{cm}\). Both A-row and T-row measurements are affected by non-line-of-sight (NLoS) propagation in a forest, but they are handled differently in this study. Because the anchors are static and the inter-anchor graph is redundant, NLoS-corrupted A-row ranges are geometrically inconsistent with the confirmed network and are detected and rejected by cross-validation gating (Sec.~\ref{sec:discovery_onlineCalibration}); the A-row distances that enter the network are therefore effectively line-of-sight, and then the network is built upon them. By comparison, the tag moves through the area, so each T-row link is observed only once per pose and is subject to persistent body shadowing~\cite{dardari2009ranging}; these effects cannot be rejected in the same way, and thus its systematic part is modeled by the per-anchor bias $b_i$ while their transient part is suppressed by a robust (Huber) filter during tracking~\cite{huber1964robust}. As a result, only the T-row needs a distance-bias term in our model.

\begin{figure}[t]
\centering
\includegraphics[width=\columnwidth]{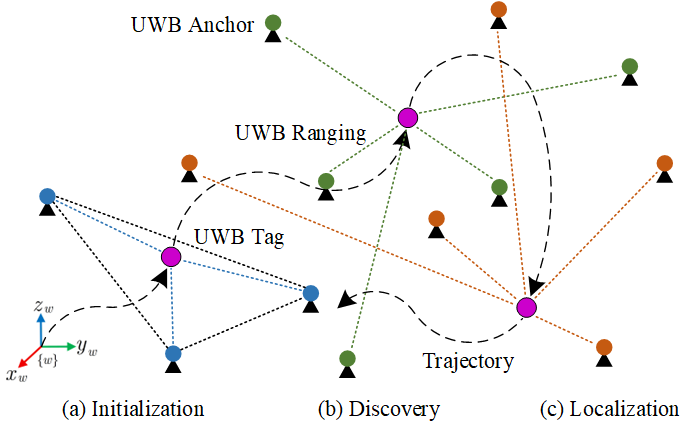}
\caption{Overview of the proposed ScaleUWB. Anchor-anchor distances are not fully shown here. (a) The initialization, including the network and the initial position of the tag, will be completed based on the anchor-anchor and tag-anchor distances (blue nodes). (b) The UWB tag moves around the environment to discover the unknown anchors and simultaneously adds them to the known network (green and orange nodes). (c) The UWB tag utilizes known anchors for localization (purple nodes).} 
\label{fig:structure}
\end{figure}

\subsection{System Structure}

Fig.~\ref{fig:structure} illustrates the step-by-step working mechanism of the proposed ScaleUWB, which is mainly composed of three parts: (1) initialization, (2) incremental anchor discovery with online calibration, and (3) localization. Since anchors are deployed randomly in the environment, their local coordinates are unknown. The UWB tag constructs a metric anchor network based on inter-anchor distances, and then expands and self-calibrates the network as it traverses the environment. 

\subsection{Signal Schedule Design}

As mentioned before, for ScaleUWB, two main tasks are necessary: one is to discover all UWB anchors deployed in the area for network construction, and the other is to determine which anchors to range for tag localization. To do this, we implemented a predefined time-division signal schedule, which exposes two measurement modalities of markedly different statistics: anchor-anchor (A-row) and tag-anchor (T-row). 

\begin{figure}[t]
\centering
\includegraphics[width=\columnwidth]{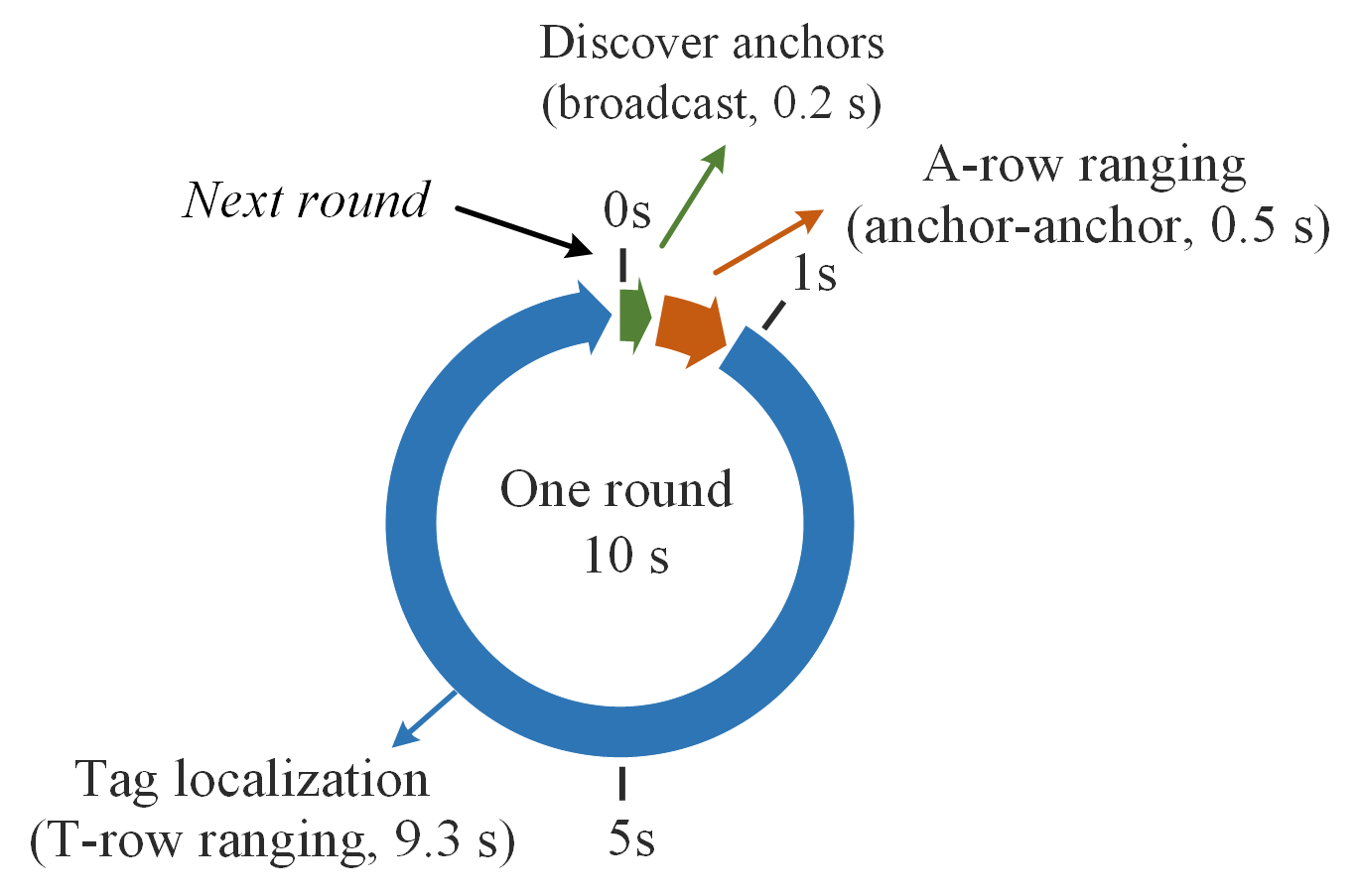}
\caption{Signal schedule of ScaleUWB. Each round consists of three parts: (1) Anchor discovery (0.2 s), in which the tag registers newly reachable anchors; (2) A-row ranging (0.5 s), where co-visible anchors range one another to build and self-calibrate the network, and (3) Tag Localization (9.3 s), during which the tag is tracked continuously. The timing parameters are set empirically and leave clear room for further optimization; in particular, tightening the discovery and A-row ranging slots would further increase the share of time devoted to localization.}
\label{fig:signalschdule}
\end{figure}

As the anchors are static after deployment, their pairwise ranges are temporally stationary and only need to be sampled sparsely. Co-visible anchors can therefore range one another at a low duty cycle, yielding high-precision inter-anchor range measurements/constants (\(\sigma_A \approx 5\) cm with double-sided two-way ranging algorithm on the DW1000-based devices used in the ScaleUWB \cite{neirynck2016alternative}. The mobile tag, by contrast, interrogates the subset of anchors within the radio range in a round-robin fashion, as shown in Fig.~\ref{fig:signalschdule}. The broadcast communication is referenced to the method demonstrated in a previous study \cite{zuoyaliu2025a}. 

The DW1000 UWB chip used in ScaleUWB requires a normal anchor-anchor ranging to be approximately 18 ms with the ranging timeout included under the UWB channel configuration adopted in this study (Channel 2, PRF 16 MHz, preamble length 2028, and data rate 110 kbps). The anchor-anchor ranging is triggered by the tag through a command packet sent to the target anchor, and the resulting measurement is then transmitted back to the tag, which adds another time slot of about 5 ms to wait for the ranging result. Consequently, the total time budgeted by the tag for one anchor-anchor ranging is approximately 23 ms. 

To improve the system's communication efficiency, the tag is limited to ranging with five anchors per cycle at most. As a result, each anchor pair can obtain up to two A-row distance measurements within the A-row ranging slot of 0.5 s. This cap incurs no loss of information, since only a local neighborhood is audible at any instant. Moreover, the schedule is spatially adaptive, so full anchor coverage is attained through tag motion as the audible neighborhood shifts along the trajectory. This mechanism suffices to achieve full anchor coverage and accurate localization across the whole area while keeping the per-cycle radio traffic bounded and simultaneously supplying the multi-viewpoint constraints required for incremental anchor self-calibration. Compared with the A-row ranges, the T-row ranges are substantially noisier (\(\sigma_T \approx 20\) cm), owing to the tag motion and tree-induced non-line-of-sight (NLoS) propagation. 

\subsection{Self-Expanding Localization}
\subsubsection{Initialization}

Notably, to simplify the approach, we only consider 2D localization for all the devices and assume that all anchors have the same height to the ground level. While all UWB anchors are placed around the environment randomly, their local positions at the starting point of the tag are unknown. However, benefiting from the communication ability of the UWB technique \cite{sahinoglu2008}, the UWB tag can broadcast a communication packet to discover nearby anchors and use the anchor-anchor and tag-anchor distances to respectively complete the initialization for the anchor network and the initial position of the tag. In addition, this work ignores the reflection or mirror flip \cite{moore2004robust} of the anchors as it does not matter when we only consider relative localization between tag and anchors. Then, the initial position of the tag can be determined accordingly through multilateration.

\subsubsection{Incremental Anchor Discovery and Online Calibration} \label{sec:discovery_onlineCalibration}

\begin{figure}[t]
\centering
\includegraphics[width=\columnwidth]{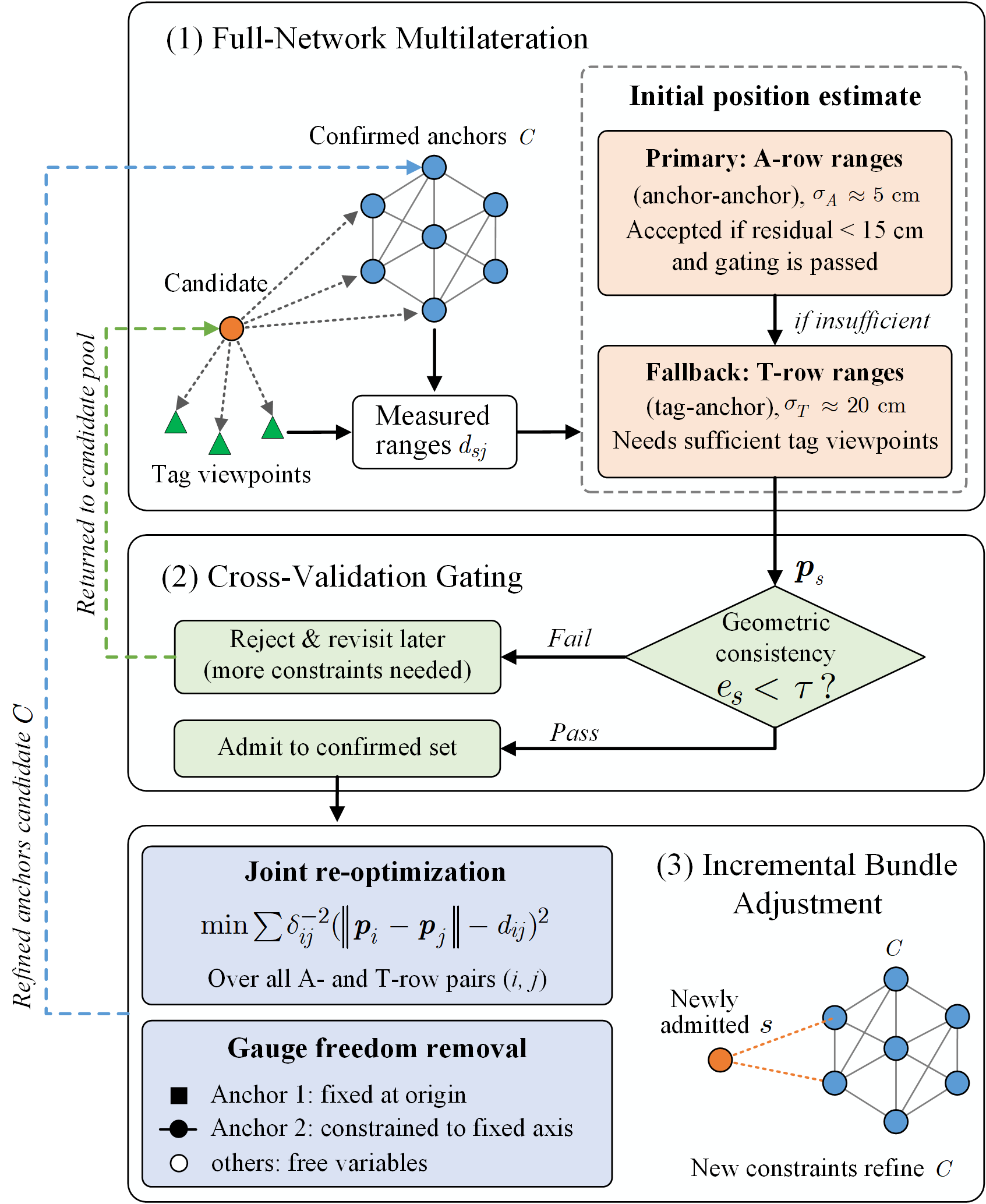}
\caption{Overview of the ScaleUWB framework. Each newly discovered anchor is positioned by (1) full-network multilateration, verified by (2) cross-validation gating, and refined by (3) incremental bundle adjustment.}
\label{fig:framework}
\end{figure}

In this process, the UWB tag first moves around the site and transmits the same broadcast communication packet to discover all other unknown anchors. To improve the network quality, online calibration is performed after each round of discovery, which was set to a period of 10 s, as shown in Fig.~\ref{fig:signalschdule}. As anchors are discovered and admitted incrementally, a naive scheme would accumulate errors for later discovered anchors in the process \cite{savvides2001dynamic}. To avoid this while improving the network accuracy with its growth, an online network refinement is implemented in the ScaleUWB, as shown in Fig.~\ref{fig:framework}.

First, each newly discovered anchor is positioned through least-squares (LS) multilateration using distance measurements to the currently known anchors within its ranging capability. LS enables rapid localization of each anchor upon discovery owing to its computational efficiency and deterministic convergence. As the number of known anchors increases, localization accuracy is improved because of the stronger constraints provided by additional anchors \cite{monica2015}. Assuming \(s\) to be the candidate anchor and \(\mathcal{N}(s)\) to be the set of confirmed anchors having a measured distance \(d_{sj}\) to \(s\), its position is then estimated by minimizing the sum of squared range residuals over \(\mathcal{N}(s)\) as:

\begin{equation}
\hat{\mathbf{p}}_s=\arg\min_{\mathbf{p}_s}\sum_{j\in\mathcal{N}(s)}\left(\left\|\mathbf{p}_s-\mathbf{p}_j\right\|-d_{sj}\right)^{2}. \tag{1}\label{eq:1}
\end{equation}

To further optimize this process, the tag-anchor and anchor-anchor measurements, namely T-row and A-row respectively, are treated asymmetrically according to their precision. Since anchors are mounted at fixed places on trees, A-row measurements between two static endpoints and are obtained and therefore more precise than T-row measurements involving the moving tag (\(\sigma_A \approx 5\) cm versus \(\sigma_T \approx 20\) cm). High-precision A-row measurements are used first. A candidate anchor is adopted through A-row multilateration, over the set \(\mathcal{N}_A(s)\) of confirmed anchors that share an A-row link with \(s\), only when its fitting residual is below 15 cm. ScaleUWB falls back to the lower-precision T-row triangulation only when A-row constraints are insufficient, which requires the tag to have observed the anchor from a sufficiently spread set of viewpoints. This ordering ensures that it dominates the anchor estimate whenever high-quality A-row information is available. 

Subsequently, cross-validation gating against the A-row inter-anchor distance is further implemented to verify geometric consistency. Specifically, for each confirmed anchor \(k\in\mathcal{N}_A(s)\), we compute the residual between the predicted and measured A-row distances \(\tilde{d}_{sk}\), and retain its supremum:

\begin{equation}
e_s=\max_{k\in\mathcal{N}_A(s)}\left|\,\left\|\hat{\mathbf{p}}_s-\mathbf{p}_k\right\|-\tilde{d}_{sk}\,\right|. \tag{2}\label{eq:2}
\end{equation}

The candidate is admitted only if \(e_s<\tau\), where \(\tau=0.40\) m is a predefined threshold. Anchors that would introduce inconsistency are rejected from the network, but can be revisited later once more constraints become available. This gating is the primary safeguard against error propagation in ScaleUWB.

Finally, after every few admitted anchors, all confirmed anchor positions are jointly re-optimized over the entire inter-anchor graph through a gauge-fixed and precision-weighted nonlinear least-squares:

\begin{equation}
\left\{\hat{\mathbf{p}}_i\right\}_{i\in\mathcal{C}}=\arg\min_{\left\{\mathbf{p}_i\right\}_{i\in\mathcal{C}}}\sum_{(i,j)\in\mathcal{E}}\frac{1}{\sigma_A^{2}}\left(\left\|\mathbf{p}_i-\mathbf{p}_j\right\|-\tilde{d}_{ij}\right)^{2}\quad \tag{3}\label{eq:3}
\end{equation}
where \(\mathcal{C}\) is the set of confirmed anchors and \(\mathcal{E}\) is the set of confirmed pairs \((i,j)\) with an inter-anchor range \(\tilde{d}_{ij}\), each weighted by the A-row precision \(1/\sigma_A^2\).

To simplify the construction of the network and remove the gauge freedom inherent in range-only self-calibration, an anchor is fixed at the origin with a 2D coordinate of $(0, 0)$, and a second one is constrained to a fixed axis with a 2D coordinate of $(d_{ij}, 0)$. All the remaining anchors serve as free variables. Crucially, the constraints contributed by newly discovered anchors propagate back to refine earlier estimates, so with the growth of the network, the accuracy of previously placed anchors is improved rather than degrades. As a result, the overall quality of the network is improved. Algorithm 1 shows the detailed processes of incremental anchor discovery and online calibration.

\begin{algorithm}[t]
\caption{Self-Expanding Anchor Network Construction and Online Self-Calibration}
\label{alg:network}
\begin{algorithmic}[1]
\Require A-row distance sets $\{d_{ij}\}$; T-row ranges $\{d_{j,t}\}$;
         \Statex thresholds $\tau_{\mathrm{fit}}\!=\!0.15$\,m, $\tau_{\mathrm{cv}}\!=\!0.40$\,m; precisions $\sigma_A,\sigma_T$;
         \Statex minimum links $L_{\min}\!=\!3$
\Ensure  confirmed-anchor set $\mathcal{C}$ and calibrated coordinates $\{\mathbf{p}_i\}_{i\in\mathcal{C}}$
\Statex \textit{// Bootstrap: seed triangle with best conditioning}
\State among all triples with pairwise A-row ranges, pick $(i,j,k)$ maximizing the minimum interior angle
\State fix gauge $\mathbf{p}_i\!\gets\!(0,0)$, $\mathbf{p}_j\!\gets\!(\tilde d_{ij},0)$, and solve $\mathbf{p}_k$ by the law of cosines
\State $\mathcal{C}\gets\{i,j,k\}$
\Repeat 
  \For{each unconfirmed anchor $s$ with $\ge L_{\min}$ A-row links to $\mathcal{C}$}
    \State $\hat{\mathbf{p}}_s \gets \arg\min_{\mathbf{p}_s}\!\sum_{j\in\mathcal{N}_A(s)}\!\big(\lVert\mathbf{p}_s-\mathbf{p}_j\rVert-\tilde d_{sj}\big)^2$ 
    \If{$\mathrm{RMSE}(\hat{\mathbf{p}}_s) < \tau_{\mathrm{fit}}$}
       \State accept candidate (A-row)
    \ElsIf{$s$ seen from diverse viewpoints}
       \State $\hat{\mathbf{p}}_s \gets$ T-row triangulation 
    \Else\ \textbf{continue}
    \EndIf
    \State $e_s \gets \max_{k\in\mathcal{N}_A(s)}\big|\,\lVert\hat{\mathbf{p}}_s-\mathbf{p}_k\rVert-\tilde d_{sk}\,\big|$ 
    \If{$e_s < \tau_{\mathrm{cv}}$} $\mathcal{C}\gets\mathcal{C}\cup\{s\}$ \textbf{else} defer $s$ \EndIf
  \EndFor
  \Statex \quad\textit{// local bundle adjustment every few admissions}
  \State $\{\mathbf{p}_i\}_{i\in\mathcal{C}} \gets \arg\min \sum_{(i,j)\in\mathcal{E}} \tfrac{1}{\sigma_A^2}\big(\lVert\mathbf{p}_i-\mathbf{p}_j\rVert-\tilde d_{ij}\big)^2$\ \ 
\Until{no new anchor is admitted}
\State \Return $\mathcal{C},\ \{\mathbf{p}_i\}_{i\in\mathcal{C}}$
\end{algorithmic}
\end{algorithm}

\subsubsection{Tag Localization}

In ScaleUWB, the mobile UWB tag is located and tracked by a recursive Bayesian filter \cite{sarkka2013bayesian}, but projected onto a plane under the assumption of a common height, so that localization is effectively 2D. All the localization is conditioned on the previously calibrated anchor network. If \(\mathbf{p}=[x,\,y]^{\top}\) denotes the tag position and \(\mathbf{p}_i=[x_i,\,y_i]^{\top}\) is the coordinate of the \(i\)-th anchor, the T-row range observation can be modeled as
\vspace{3pt}
\begin{equation}
d_i=\lVert \mathbf{p}-\mathbf{p}_i\rVert+b_i+n_i,\qquad n_i\sim\mathcal{N}\!\left(0,\sigma_T^{2}\right), \tag{4}\label{eq:4}
\end{equation}
where \(\lVert\cdot\rVert\) is the Euclidean norm, \(b_i\) the
systematic (quasi-constant) range offset of anchor \(i\)---absorbing its
antenna-delay miscalibration and mean NLOS excess, and \(n_i\) the zero-mean stochastic measurement error.
\vspace{6pt}

The system state vector with velocity can be expressed as: \(\mathbf{s}=[x,\,y,\,\dot{x},\,\dot{y}]^{\top}\), and is updated range-by-range by an extended Kalman filter (EKF) \cite{sarkka2013bayesian} used to handle the nonlinear measurement model. Since there are no velocity measurement data in ScaleUWB, a constant-velocity model is used in the filter. In addition, ScaleUWB assimilates each T-row range the moment it arrives. Every range enters as a single scalar correction against the model \(h(\mathbf{s})=\lVert\mathbf{p}-\mathbf{p}_i\rVert\) to the anchor that produced it.

A single range only constrains the radial direction toward its anchor, so no individual correction can fix the planar position on its own. As shown in Fig.~\ref{fig:framework}, within each ranging cycle (typically around \(\approx\!150\) ms), the five audible anchors report in rapid succession. Propagating the state between these successive scalar corrections fuses their mutually non-collinear bearings into a fully observable fix. This scheme recovers the geometry of a multilateration solution, yet absorbs the irregular per-anchor arrival schedule and the frequent range dropouts of the UWB channel without stalling. At each epoch, it is therefore equivalent to a joint multi-anchor update under common linearization.

To attenuate the heavy-tailed NLOS contamination characteristic of forest canopy, each scalar correction is robustified by an M-estimation (Huber) rule~\cite{huber1964robust} keyed to the normalized innovation \(z=|v|/\sqrt{S}\), where \(v\) is the range innovation and
\(S=\mathbf{H}\mathbf{P}\mathbf{H}^{\top}+\sigma_T^{2}\) is its covariance. The effective measurement covariance is adapted as
\vspace{3pt}
\begin{equation}
R_{\mathrm{eff}}=\begin{cases}\sigma_T^{2}, & z\le k_H,\\[2pt] \sigma_T^{2}\,(z/k_H)^{2}, & k_H<z<\sqrt{\gamma},\\[2pt] \infty\ (\text{rejected}), & z\ge\sqrt{\gamma},\end{cases} \tag{5}\label{eq:5}
\end{equation}
so that moderate residuals are continuously down-weighted and gross outliers beyond the \(\sqrt{\gamma}\) gate are rejected (\(k_H=2.5\), \(\gamma=25\), a \(5\sigma\) innovation gate). Finally, a Rauch--Tung--Striebel (RTS) backward recursion is used to smooth the forward estimate, delivering the fixed-interval smoothed trajectory and its covariance, as shown in Algorithm 2.

\begin{algorithm}[t]
\caption{Tag Localization (Sequential Huber-EKF + RTS)}
\label{alg:localization}
\begin{algorithmic}[1]
\Require calibrated anchors $\{\mathbf{p}_i\}$; de-biased T-row stream $\{(t_k,i_k,d_k)\}$;
         initial position $\mathbf{p}_0$; parameters $\sigma_T,k_H,\gamma$
\Ensure  smoothed trajectory $\{\hat{\mathbf{s}}_k^{s}\}$ and covariances $\{\mathbf{P}_k^{s}\}$
\State initialize state $\mathbf{s}=[\mathbf{p}_0,\mathbf{0}]^{\top}$ and covariance $\mathbf{P}$
\For{each incoming range $(t_k,i_k,d_k)$}
  \State constant-velocity prediction of $(\mathbf{s},\mathbf{P})$ over $\Delta t = t_k-t_{k-1}$
  \Statex \quad\textit{// scalar correction against the single anchor $i_k$}
  \State $v \gets d_k-\lVert\mathbf{p}_{i_k}-\mathbf{s}_{xy}\rVert$;\quad
         $z \gets |v|/\sqrt{S}$ \Comment{normalized}
  \If{$z^2 \ge \gamma$}
     \State reject the measurement \Comment{NLOS gate}
  \Else
     \State EKF update with Huber-inflated noise
            $R_{\mathrm{eff}}=\sigma_T^2$ 
     \State if $z\le k_H$, else $R_{\mathrm{eff}}=\sigma_T^2 (z/k_H)^2$
  \EndIf
\EndFor
\State backward RTS pass to smooth the forward estimates
\State \Return $\{\hat{\mathbf{s}}_k^{s}\},\ \{\mathbf{P}_k^{s}\}$
\end{algorithmic}
\end{algorithm}

\section{Staged Self-Calibration}

For the trajectory estimated by the online estimator in Section III, two \emph{systematic} (non-zero-mean) error sources exist and cannot be eliminated by recursive filtering. First, as shown in Eq.~\eqref{eq:4}, each T-row distance measurement to anchor \(i\) is corrupted by a quasi-constant range offset \(b_i\) that consists of the miscalibration of the antenna delay of the devices, a range bias that changes with the measured distance, and the mean NLOS excess over its coverage region \cite{dardari2009ranging}. Second, a residual bias is included in the self-calibrated anchor coordinate \(\mathbf{p}_i\). In contrast to \emph{online} tag localization, which operates causally during anchor discovery, the staged self-calibration is an \emph{offline} batch procedure over the entire trajectory that jointly identifies and removes both error sources. It is formulated entirely in the UWB measurement domain and requires no external ground truth. Hence, it remains deployable. Algorithm 3 shows the detailed process of the staged self-calibration.

\subsection{T-row Range Bias Estimation}

To simplify the problem, the first error source is modeled as a single lumped range bias per anchor. Taking the current trajectory as a pseudo-reference, the per-anchor range bias is identified by the robust estimator as:

\begin{equation}
\hat{b}_i=\operatorname{median}_{\,m:\,i_m=i}\big(d_m-\lVert \mathbf{x}_{k_m}-\mathbf{p}_{i}\rVert\big), \tag{6}\label{eq:6}
\end{equation}
where the index \(m=(k_m,i_m,d_m)\) is associated with tag position at time \(k_m\), the corresponding anchor \(i_m\), and the measured distance \(d_m\). The median provides robustness against the heavy-tailed NLOS residuals, and the de-biased distances \(d_m-\hat{b}_{a_m}\) are used in all subsequent tracking. In the deployment of the study, the estimated range bias reaches up to approximately 30 cm, dominated by the mean NLOS excess under the forest canopy. 

\subsection{Joint Anchor Network Refinement}

As mentioned before, residual error in the anchor network is independent of the range bias. It therefore cannot be removed by bias correction alone and must be addressed jointly. To address this issue, we refine anchor positions and per-anchor biases together while keeping the current trajectory fixed by solving the gauge-fixed problem \cite{grisetti2010graphslam}

\begin{equation}
\begin{split}
\min_{\{\mathbf{p}_i\},\{b_i\}}\; &\sum_{m\in\mathcal{M}}\rho_H\!\left(\frac{\lVert \mathbf{x}_{k_m}-\mathbf{p}_{i_m}\rVert+b_{i_m}-d_m}{\sigma_T}\right) \\
&+\sum_{(i,j)\in\mathcal{E}}\!\left(\frac{\lVert \mathbf{p}_i-\mathbf{p}_j\rVert-\tilde d_{ij}}{\sigma_A}\right)^{2}
+\lambda\!\sum_{i\in\mathcal{C}} b_i^{2},
\end{split}
\tag{7}\label{eq:7}
\end{equation}
subject to the gauge constraints of Eq.~\eqref{eq:3}. Three terms are included in Eq.~\eqref{eq:7}. The first (data) term fits the bias-corrected T-row ranges to the trajectory under a Huber loss \(\rho_H(\cdot)\), which eliminates the influence of NLOS outliers. The second (geometric) term keeps the anchors consistent with the high-precision A-row distances. Since A-row distance measurements are far more reliable than T-row ones \(1/\sigma_A \gg 1/\sigma_T\), this term fixes the network scale and shape and avoids the trivial solution in which the anchors collapse onto the trajectory. The third item is a small penalty (Tikhonov prior) imposed on the biases, which keeps them identifiable.

\subsection{EM Alternation and Convergence}

Using an EM-style scheme, we solve Eq.~\eqref{eq:7}, since it is high-dimensional and non-convex, which can be divided into two simple sub-problems:

\begin{itemize}
\tightlist
\item
  \textbf{E-step:} We fix the anchor coordinates \(\{\mathbf{p}_i\}\) and biases \(\{b_i\}\) and re-estimate the trajectory with the Huber-EKF and RTS smoother~\cite{sarkka2013bayesian} applied to the de-biased distance \(d_m-b_{i_m}\);
\item
  \textbf{M-step:} We fix the trajectory and update the anchor coordinates \(\{\mathbf{p}_i\}\) and biases \(\{b_i\}\) by minimizing Eq.~\eqref{eq:7} through Levenberg--Marquardt.
\end{itemize}

Each step decreases the same objective, eliminating the systematic bias and thus improving the overall positioning accuracy. Based on the experimental results, the time-synchronized error drops steadily from 24 cm to 15 cm and converges after 12 iterations, showing the removal of real systematic bias rather than noise overfitting in this procedure. Moreover, these two corrections are complementary: bias estimation handles antenna delay and especially the mean NLOS error (decrease from 24 cm to 18 cm), while the joint refinement additionally corrects the residual anchor coordinate error (further decrease from 18 cm to 15 cm).

\begin{algorithm}[t]
\caption{Staged Self-Calibration}
\label{alg:staged}
\begin{algorithmic}[1]
\Require confirmed anchors $\{\mathbf{p}_i\}_{i\in\mathcal{C}}$ and online trajectory
         $\{\mathbf{x}_k\}$ from tag localization; T-row set $\mathcal{M}=\{(k_m,i_m,d_m)\}$;
         A-row distances $\{\tilde d_{ij}\}$; weights $\sigma_T,\sigma_A,\lambda$
\Ensure  calibrated anchors $\{\mathbf{p}_i\}$, per-anchor biases $\{b_i\}$,
         refined trajectory $\{\mathbf{x}_k\}$
\Statex \textit{// A. Per-anchor range-bias estimation (Eq.~\eqref{eq:6})}
\For{each confirmed anchor $i\in\mathcal{C}$}
  \State $b_i \gets \operatorname{median}_{\,m:\,i_m=i}\big(d_m-\lVert \mathbf{x}_{k_m}-\mathbf{p}_i\rVert\big)$
\EndFor
\Statex \textit{// C. EM alternation}
\Repeat
  \Statex \quad\textit{// E-step: trajectory given fixed network and biases}
  \State $\{\mathbf{x}_k\} \gets$ Huber-EKF\,+\,RTS on de-biased ranges $d_m-b_{i_m}$
  \Statex \quad\textit{// B. M-step: joint anchor--bias refinement (Eq.~\eqref{eq:7}), gauge-fixed}
  \State $\{\mathbf{p}_i\},\{b_i\} \gets \displaystyle\arg\min$ \{ data $+$ geometric $+$ bias-prior \} \ by Levenberg--Marquardt
\Until{objective change $<\epsilon$ \quad(typically ${\sim}12$ rounds)}
\State \Return $\{\mathbf{p}_i\},\ \{b_i\},\ \{\mathbf{x}_k\}$
\end{algorithmic}
\end{algorithm}

\section{Experimental Setup}\label{sec:exp}
This section presents the detailed experimental setup, including the UWB devices used in this study, ground-truth reference, data collection process, and the estimation methods compared for localization performance evaluation.

\subsection{Dataset and Reference}
\begin{figure}[t]
\centering
\includegraphics[width=\columnwidth]{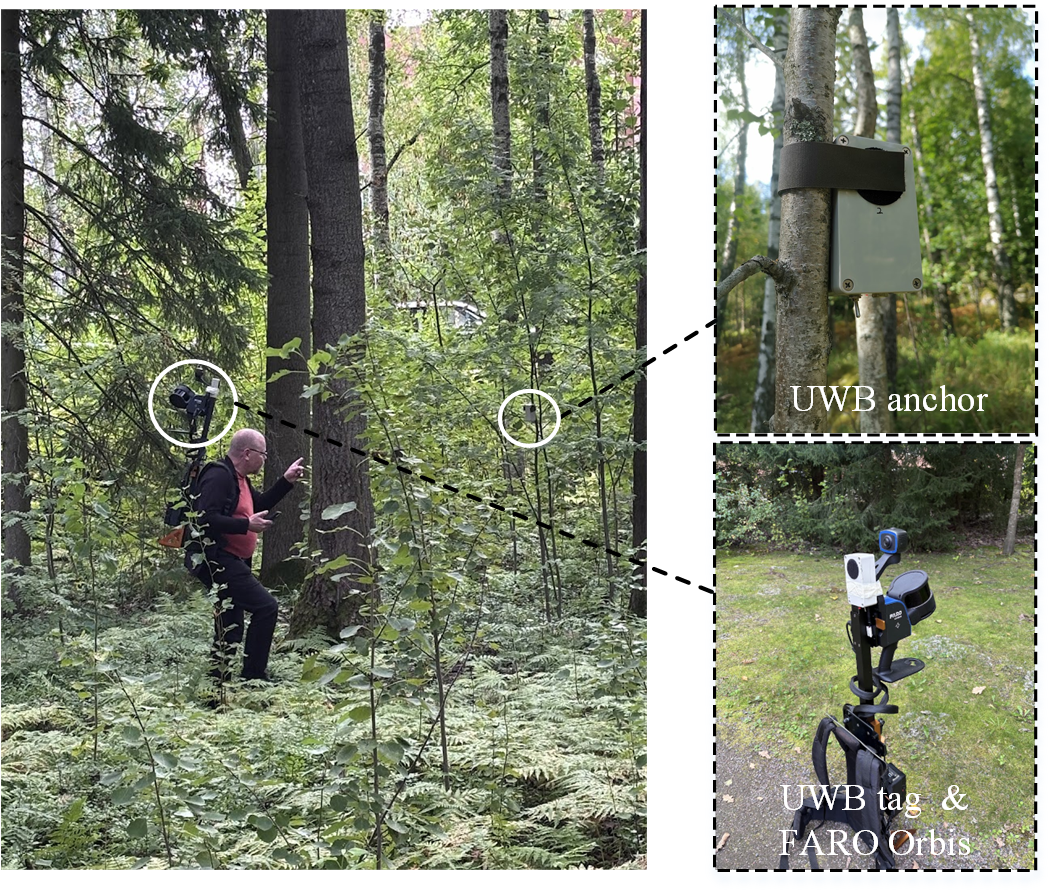}
\caption{Overview of experimental scene and devices used in ScaleUWB, and data collection methodology.}
\label{fig:setup}
\end{figure}

Experiments were conducted in a real-world forest with an area of approximately $30\,\mathrm{m} \times 50\,\mathrm{m}$. Sixteen anchors were deployed to cover the entire area, as illustrated in Fig.~\ref{fig:setup}. A mobile tag was mounted with a backpack LiDAR SLAM system (FARO Orbis). An operator carried the equipment while walking freely across the area. To establish a reliable benchmarking reference, the operator returned to the starting point, forming a closed loop so as to reduce the drift of the SLAM trajectory, providing continuous LiDAR-inertial odometry and centimeter-level reference trajectory. All UWB data were recorded on the UWB tag side through a built-in SD card for post-processing. Notably, we did not use a total station as the reference, since obtaining a continuous trajectory with it in such an environment is challenging because tree trunks frequently occlude the line of sight of the prism. The collected dataset comprises one freely walking trajectory, totaling 923 s and approximately 357 m. 

The reference trajectory was produced by a FARO Orbis mobile laser scanner (ranging precision of $5$ mm, $1\sigma$; range up to $120$ m), which integrates a multi-beam LiDAR with an inertial measurement unit (IMU) and reconstructs the sensor pose through LiDAR-inertial SLAM. At each point, the high-rate IMU provides short-term motion prediction that is corrected by registering successive LiDAR scans against an incrementally built map, yielding a continuous six-degree-of-freedom trajectory. As the operator returned to the starting point, the resulting closed loop enabled loop-closure optimization, redistributing the accumulated drift and improving the global consistency of the trajectory. As demonstrated in~\cite{liikonen2026faro}, the FARO Orbis backpack system can achieve decimeter-level absolute positioning under a forest canopy, with a considerably higher \emph{local} (intra-trajectory) accuracy of $2$–$4$ cm~\cite{zhou2024f2lslam}, which is sufficient for assessing the performance of ScaleUWB. Since the UWB tag was co-mounted with the scanner (see Fig.~\ref{fig:setup}), the SLAM-estimated trajectory serves as a high-precision reference for the tag position. Any constant lever-arm offset between the tag and the scanner is absorbed by the rigid alignment used during the evaluation.

\subsection{Evaluation Metrics}

\subsubsection{Anchor-Network Quality}

For self-calibrated anchor network, which has no surveyed ground truth, we report the inter-anchor self-consistency: the degree to which the estimated coordinates reproduce the measured A-row distances. Over the set $\mathcal{E}_{\mathrm{A}}$ of confirmed anchor pairs, the network self-consistency RMS is expressed as:
\begin{equation}
  \mathrm{RMS}_{\mathrm{net}}
    =\sqrt{\frac{1}{|\mathcal{E}_{\mathrm{A}}|}
      \sum_{(i,j)\in\mathcal{E}_{\mathrm{A}}}
      \big(\lVert\hat{\mathbf{p}}_i-\hat{\mathbf{p}}_j\rVert
            -d^{\mathrm{A}}_{ij}\big)^2 } .
  \label{eq:netrms}
\end{equation}

Because it compares only pairwise distances, $\mathrm{RMS}_{\mathrm{net}}$ is invariant to the rigid and reflection gauge of Eq.~\eqref{eq:3} and thus measures internal geometric quality without external reference. A small $\mathrm{RMS}_{\mathrm{net}}$ indicates a self-consistent network but does not by itself bound absolute metric accuracy, since a residual near-common scale error in the ranges affects all distances proportionally; absolute accuracy is therefore assessed only through the trajectory error of \eqref{eq:error}, with its reference carrying true metric scale.

\subsubsection{Localization Performance}

To evaluate the localization accuracy of ScaleUWB, we aligned two trajectories first in time and then in space based on the method demonstrated in \cite{umeyama1991least, zhang2018tutorial}, since both systems have different clock references. The clock offset $\Delta t$ was found by a one-dimensional search that minimizes the aligned root-mean-square-error (RMSE), and the reference position $\mathbf{g}(t)$ was linearly interpolated to each matched epoch. Only epochs within the temporal overlap were retained. The residual rigid and reflection freedom were removed by Procrustes fit: rotation $\mathbf{R}$ and translation $\mathbf{t}$ (reflection permitted, scale fixed) that best map the estimated trajectory onto the reference:
\begin{equation}
  (\mathbf{R},\mathbf{t})=\arg\min_{\mathbf{R},\mathbf{t}}
    \sum_{k}\big\lVert \mathbf{R}\hat{\mathbf{x}}_k+\mathbf{t}
                        -\mathbf{g}(t_k+\Delta t)\big\rVert^2 .
  \label{eq:procrustes}
\end{equation}

The position error was then expressed as the Euclidean distance of corresponding position points after alignment:
\begin{equation}
  e_k=\big\lVert \mathbf{R}\hat{\mathbf{x}}_k+\mathbf{t}
                 -\mathbf{g}(t_k+\Delta t)\big\rVert ,
  \label{eq:error}
\end{equation}

Finally, the localization accuracy was evaluated by computing the RMSE of the error magnitude $e_k$ at epoch $k$ over the common valid-epoch set $\mathcal{C}$:
\begin{equation}
  \mathrm{RMSE}(e)=\sqrt{\frac{1}{|\mathcal{C}|}\sum_{k\in\mathcal{C}}e_k^2}.
  \label{eq:rmse}
\end{equation}

In addition to the RMSE, other statistic results were also considered in this study to characterize typical and tail accuracy robustly to occasional NLoS outliers, including the standard deviation (STD), the maximum (MAX) and minimum (MIN) errors, as well as the 68th and 95th percentile errors (P68 and P95) of the empirical cumulative distribution function (CDF) of set $\mathcal{C}$.

\section{Experimental Results and Analysis} \label{sec:results}

\subsection{Localization Performance}

Fig. 5 shows the estimated anchor positions, the tag trajectory, and the corresponding localization errors, together with the SLAM reference. Table~\ref{tab:statistic_results} presents a summary of the localization error. A total of 14951 localization points were included in the common valid-epoch set $\mathcal{C}$. It can be seen from the table that most localization errors, especially within the central region of the test site, are within 20\,cm. Quantitatively, localization points inside the anchor network achieve a median error of 12.4\,cm, with $92\%$ of epochs below 20\,cm, whereas those on the network periphery degrade to a median of 17.0\,cm (a mean of 18.8\,cm, P90 of 34.6\,cm), with only $64\%$ of epochs below 20\,cm. The error is positively correlated with the distance from the network centroid. The central points are surrounded by anchors and thus enjoy favourable geometry (low GDOP), so that their range noises are mapped into small localization errors. However, for boundary points, e.g., around anchors S8, localization relies more heavily on the outermost anchors, which are the most affected by NLoS and carry the largest calibrated range biases (e.g., S7 at -31.6\,cm, see Fig.~\ref{fig:anchor_bias}). In addition, S8 lies at the western edge of the network, so the tag there is constrained by anchors on essentially one side (high GDOP), which amplifies range noise into position error. As a result, the error around S8 rises to a median of around 32\,cm, more than twice that attained in the central region (12\,cm), even though S8 itself is a well-calibrated bootstrap anchor (bias -4.7\,cm, see Fig.~\ref{fig:anchor_bias}).

\begin{figure}[!t]
\centering
\includegraphics[width=\columnwidth]{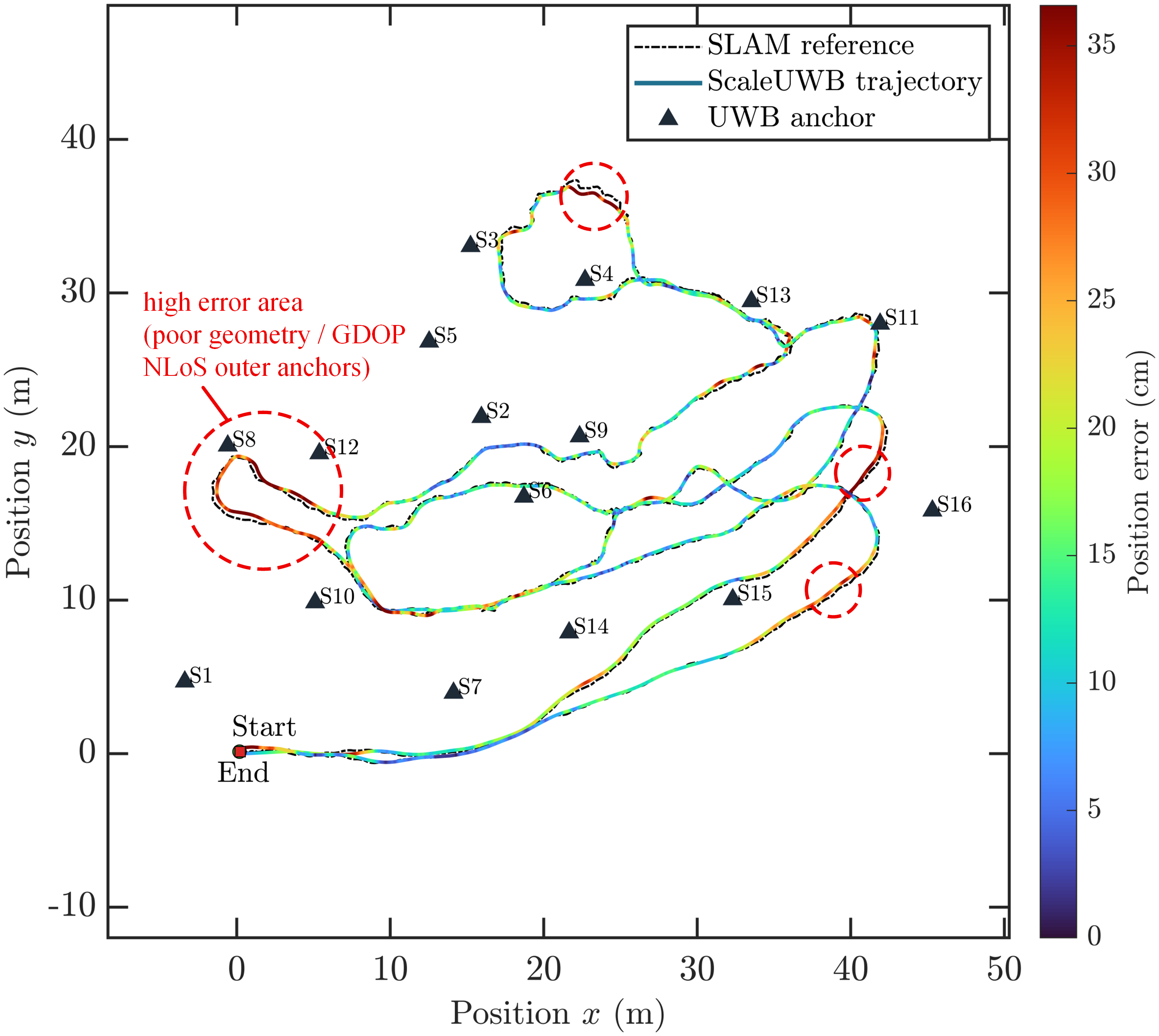}
\caption{Estimated anchor positions and tag trajectory, and corresponding localization errors along with the SLAM reference. Note that the anchors are indexed by order in which they are discovered.}
\label{fig:trajectory}
\end{figure}

\begin{figure}[!t]
\centering
\includegraphics[width=\columnwidth]{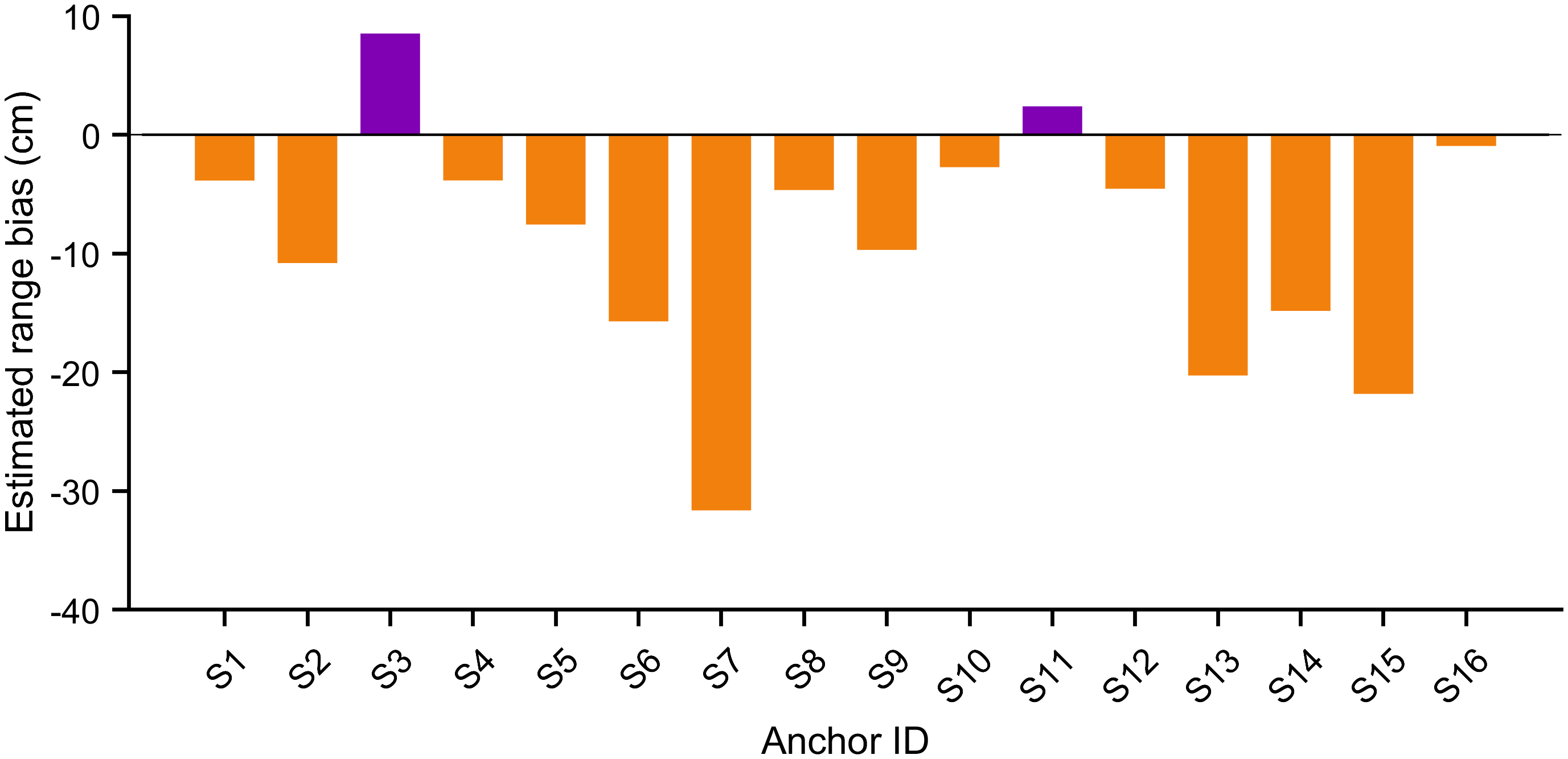}
\caption{Estimated T-row range bias of each anchor obtained by the staged self-calibration. The largest biases occur at the outer, NLoS-prone anchors (e.g., S7 at -31.6\,cm)}.
\label{fig:anchor_bias}
\end{figure}

\begin{figure}[!t]
\centering
\includegraphics[width=\columnwidth]{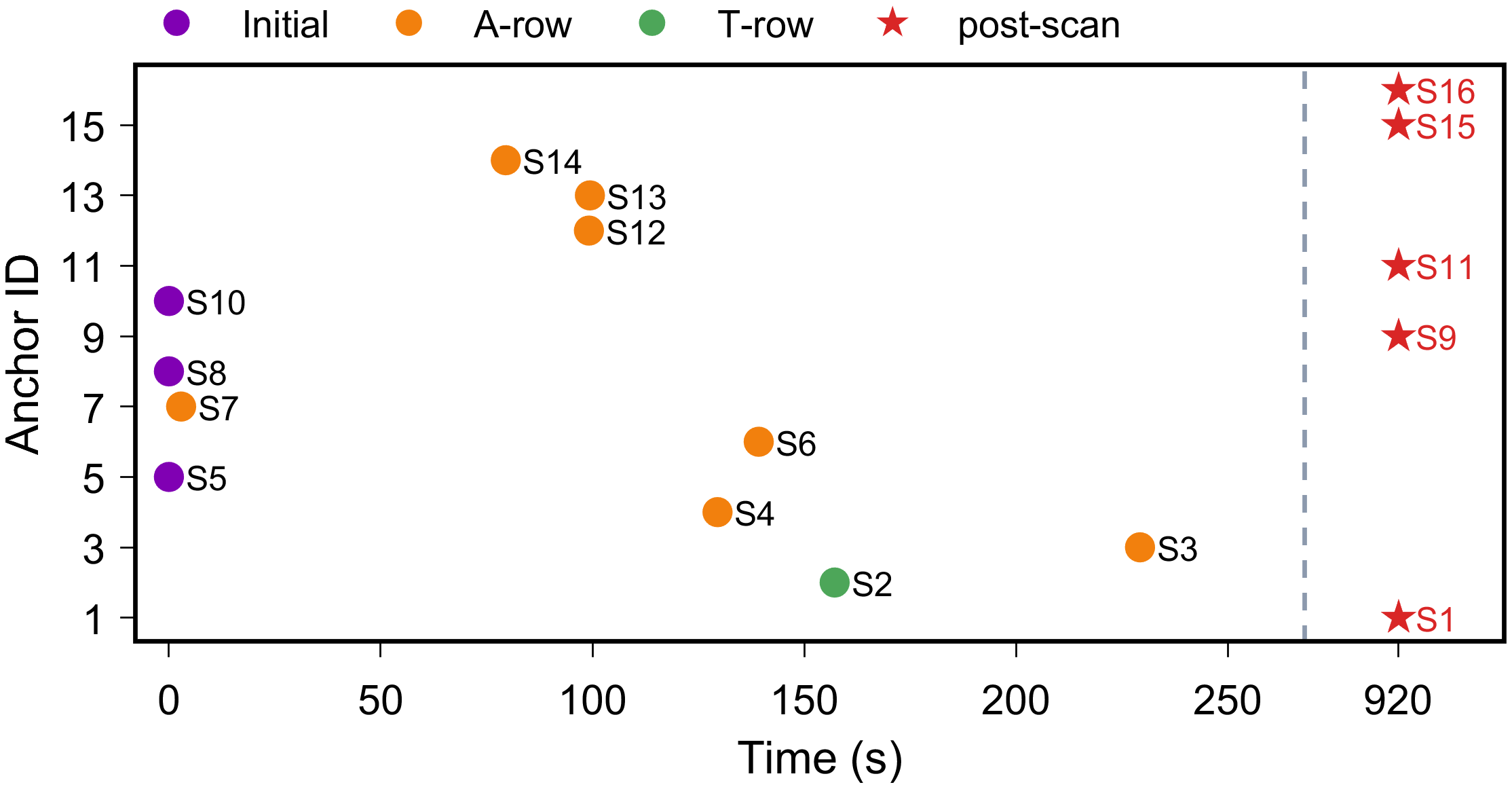}
\caption{Timestamp at which each anchor is added to the network. The color indicates which mechanism confirmed the anchor. Post-scan anchors have no online discovery time and are drawn at the end-of-stream time around 920\,s. The time axis is compressed beyond 250\,s.}
\label{fig:anchor_discovery}
\end{figure}

\begin{table}[!tbh]
\centering
\caption{Localization error statistics of ScaleUWB over the $|\mathcal{C}|=14{,}950$ time-paired epochs, unit in [cm].}
\label{tab:statistic_results}
\setlength{\tabcolsep}{6pt}          
\renewcommand{\arraystretch}{1.5}   
\small                               
\begin{tabular}{ccccccc}             
\hline
RMSE & Mean & STD & MAX & MIN & P68 & P95 \\
\hline
19.3 & 16.9 & 9.5 & 61.7 & 0.17 & 19.0 & 36.6 \\
\hline
\end{tabular}
\end{table}

Fig.\ref{fig:anchor_discovery} reports the timestamp at which each anchor is added to the network and the mechanism by which it is confirmed. It can be seen from the figure that the network expands rapidly from the three-anchor bootstrap seed. Eleven out of the sixteen anchors are confirmed online within the first around within 250\,s, predominantly through A-row multilateration with occasional T-row fallback. The remaining five anchors are recovered only in the offline post-scan pass. These anchors are the outermost, NLoS-prone ones that fail the online cross-validation gate during the walk and are therefore added at the end of the stream based on the ScaleUWB framework shown in Fig.~\ref{fig:framework}. 

The test results show that the cross-validation gate is essential to ensuring the correct construction of the anchor network and the precise localization of the mobile tag. Without cross-validation gating, only nine of the sixteen anchors can be determined, and the median and RMSE degrade to approximately 32.4\,cm and 69.9\,cm respectively. The gate defers the unreliable outer anchors to the offline post-scan pass instead of admitting them online, thereby preventing an NLoS-corrupted anchor from distorting the seed geometry and, more importantly, propagating errors to subsequently discovered anchors.

\subsection{Comparison with Baseline Methods}
\begin{figure}[!t]
\centering
\includegraphics[width=\columnwidth]{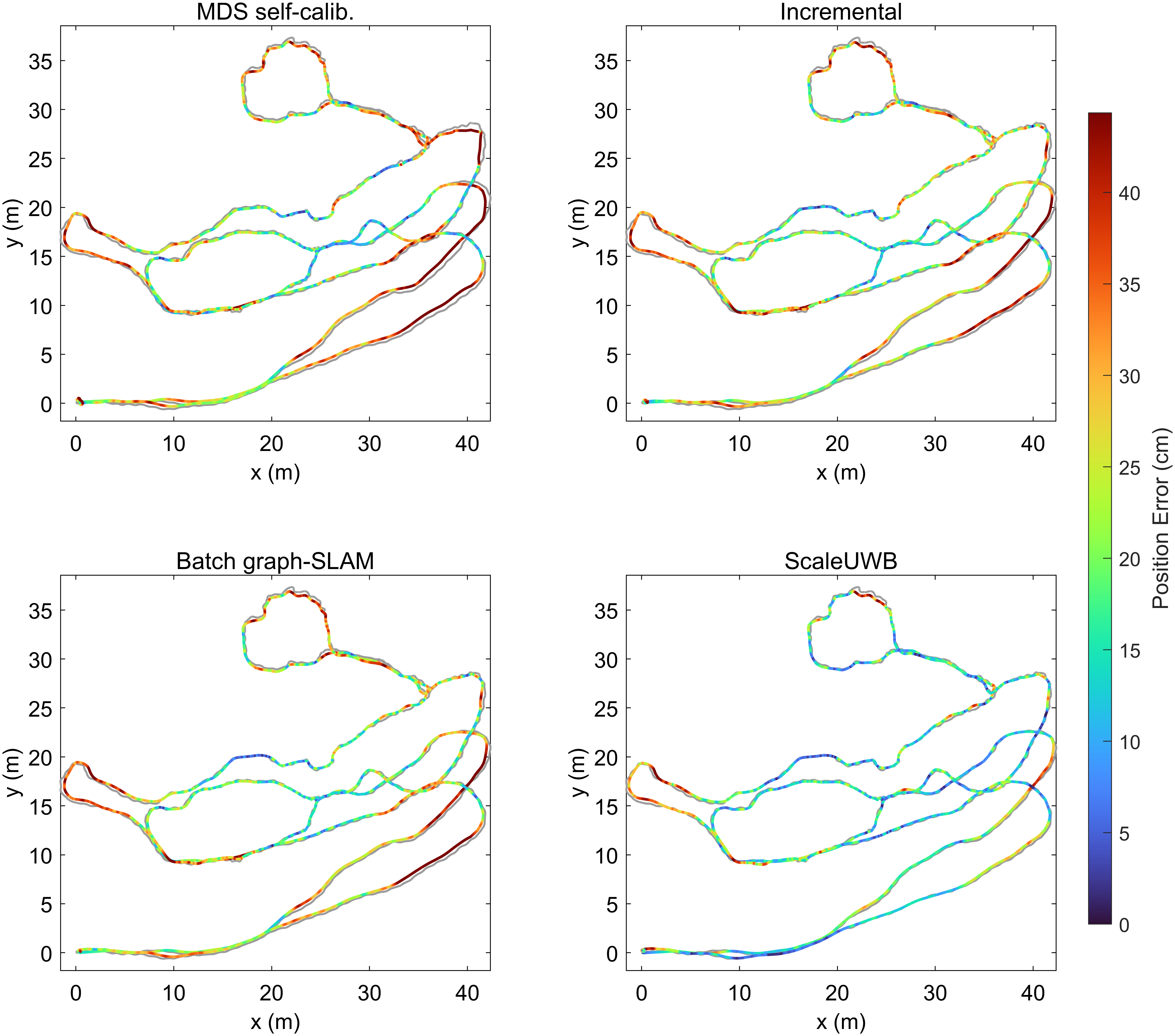}
\caption{Trajectories and localization errors along with the SLAM reference (gray) of different estimation methods.}
\label{fig:cmp1}
\end{figure}

\begin{figure}[!t]
\centering
\includegraphics[width=\columnwidth]{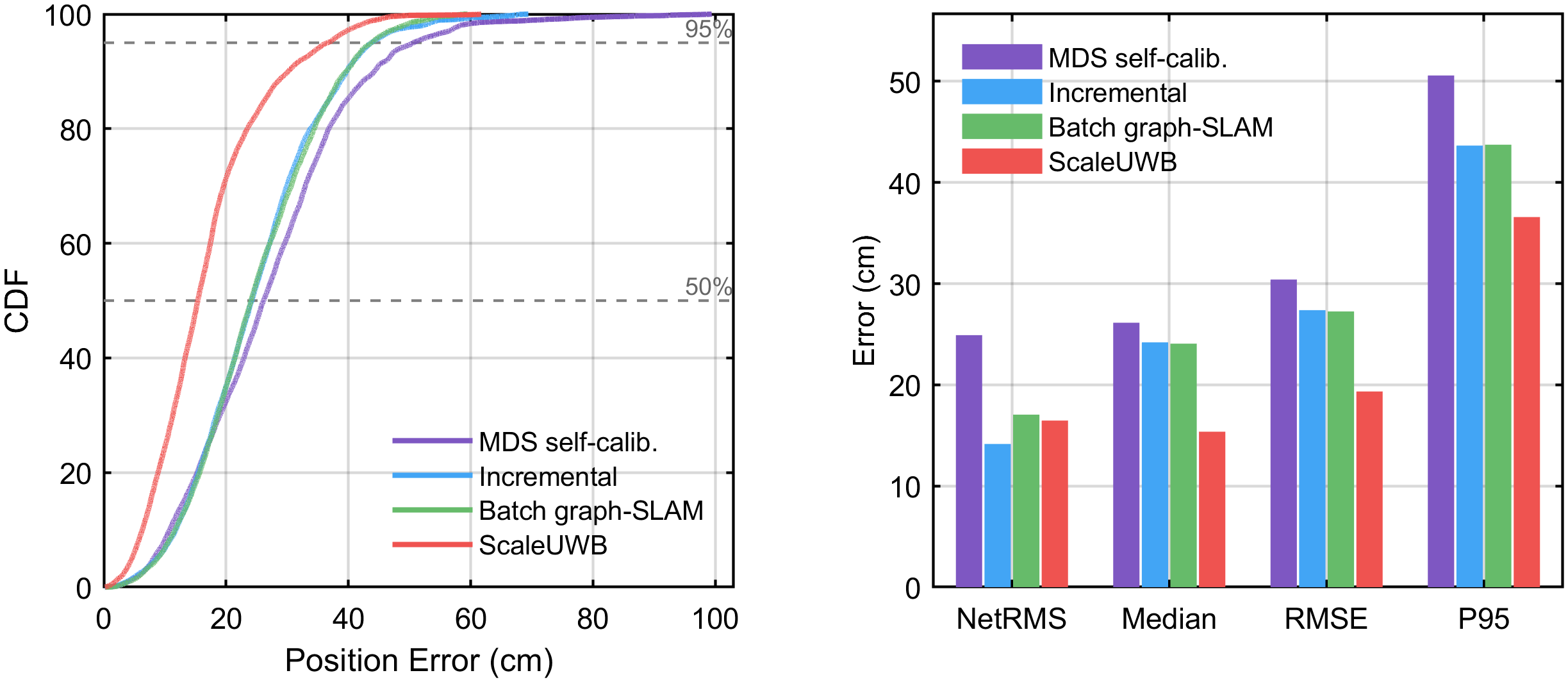}
\caption{Localization error CDF (left) and median/RMSE/P95 errors by method (right).}
\label{fig:cmp2}
\end{figure}

In this subsection, we compare ScaleUWB against three self-calibration/localization baselines on the same dataset: MDS-based self-calibration, incremental localization without calibration, and a batch graph-SLAM solver. These methods span the range of geometry-only approaches, from closed-form global embedding (MDS)~\cite{shang2003,shang_mds}, through naive incremental localization~\cite{corbalan2023,delama2025}, to fully joint batch optimization (graph-SLAM)~\cite{grisetti2010graphslam}, all evaluated time-paired against the LiDAR-SLAM ground truth. Table~\ref{tab:cmp} shows the comparison results of the Net-RMS, median errors, RMSE and P68 and P95 errors. Fig.~\ref{fig:cmp1} shows the estimated trajectories of different estimation methods, and Fig.~\ref{fig:cmp2} reports the corresponding error CDF and a summary of error metrics. Additionally, an estimation factor, Net-RMS calculated according to \eqref{eq:netrms} is also used to measure how well the estimated coordinates reproduce the A-row inter-anchor ranges.

Compared with incremental, batch graph-SLAM, and classical MDS baselines, ScaleUWB reduces the median error from 24.1-26.1\,cm to 15.4\,cm (a decrease of $36.1-41.0\%$) and the RMSE from 27.3-30.4\,cm to 19.3\,cm (a decrease of $29.3-36.5\%$). The common limitation of the three baselines is that they recover only the anchor geometry and leave the per-anchor tag-anchor range biases uncompensated, so the residual NLoS offsets map directly into position error, whereas ScaleUWB estimates and removes that bias explicitly. Notably, this gain does not come at the expense of network consistency. 

\begin{table}[!t]
\centering
\caption{Statistical results of ScaleUWB and the baseline methods, unit in [cm].}
\label{tab:cmp}
\setlength{\tabcolsep}{6pt}          
\renewcommand{\arraystretch}{1.25}   
\small                               
\begin{tabular}{lcccc}               
\hline
\rule{0pt}{12pt}\multirow{1}{*}{Method} & Net-RMS & Median & RMSE & P95\\
\hline
MDS self-calibration      & 24.9 & 26.1 & 30.4 & 50.6\\
Incremental (no calib.)   & 14.2 & 24.2 & 27.4 & 43.7\\
Batch graph-SLAM          & 17.1 & 24.1 & 27.3 & 43.7\\
\textbf{ScaleUWB (full)}  & 16.5 & \textbf{15.4} & \textbf{19.3} & \textbf{36.6}\\
\hline
\end{tabular}
\end{table}

In addition, geometric self-consistency is necessary but not sufficient for accurate localization. For example, the incremental baseline produces the most consistent network, yet it is no more accurate than batch graph-SLAM. By comparison, ScaleUWB achieves the best localization performance, with a Net-RMS of 16.5\,cm that is close to the incremental baseline. For the anchor network, once the geometry is consistent, further refining it yields no improvement, because the dominant residual is systematic rather than geometric. This phenomenon can also be clearly seen from the results of batch graph-SLAM. Since it has no bias term, it bends the clean anchor-anchor geometry to fit the biased tag-anchor ranges, which reduces the network performance without improving the localization. In contrast, classical MDS distorts the network by inputting the unobserved anchor pairs, giving the heaviest error tail and the worst Net-RMS. ScaleUWB avoids both pitfalls by exploiting the measurement asymmetry. It keeps the clean anchor-anchor constraints rigid and gives each anchor its own bias term for the noisier, NLoS-prone tag-anchor distance measurements, which corrects the systematic offset at its source rather than absorb it into the geometry, yielding better localization performance than the three baselines. 

Furthermore, as can be seen from the estimated trajectories shown in Fig.~\ref{fig:cmp1}, among all the four methods, the errors are distributed non-uniformly, they concentrate on the outer loops far from the center of the network and stay low in the interior. These results are consistent with the degraded geometry and the stronger NLoS exposure of the peripheral anchors in these regions. The three baselines share almost the same error geography, which indicates that the dominant error originates from an unmodeled, systematic source rather than from the particular geometry each method recovers. ScaleUWB, in contrast, improves the trajectory precisely by estimating a per-anchor range bias. Classical MDS, on the other hand, shows a slight geometric displacement of the trajectory from the reference, which distorts the reconstructed network apart from only biasing the ranges. For ScaleUWB, some warm spots with higher localization errors still remain at the farthest extremities of the trajectory, where random NLoS errors and edge-of-network geometry cannot be fully removed by range-bias calibration alone, e.g., along the leftmost segment of the trajectory.  

\subsection{Ablation and Estimator Study}

\begin{figure}[!t]
\centering
\includegraphics[width=\columnwidth]{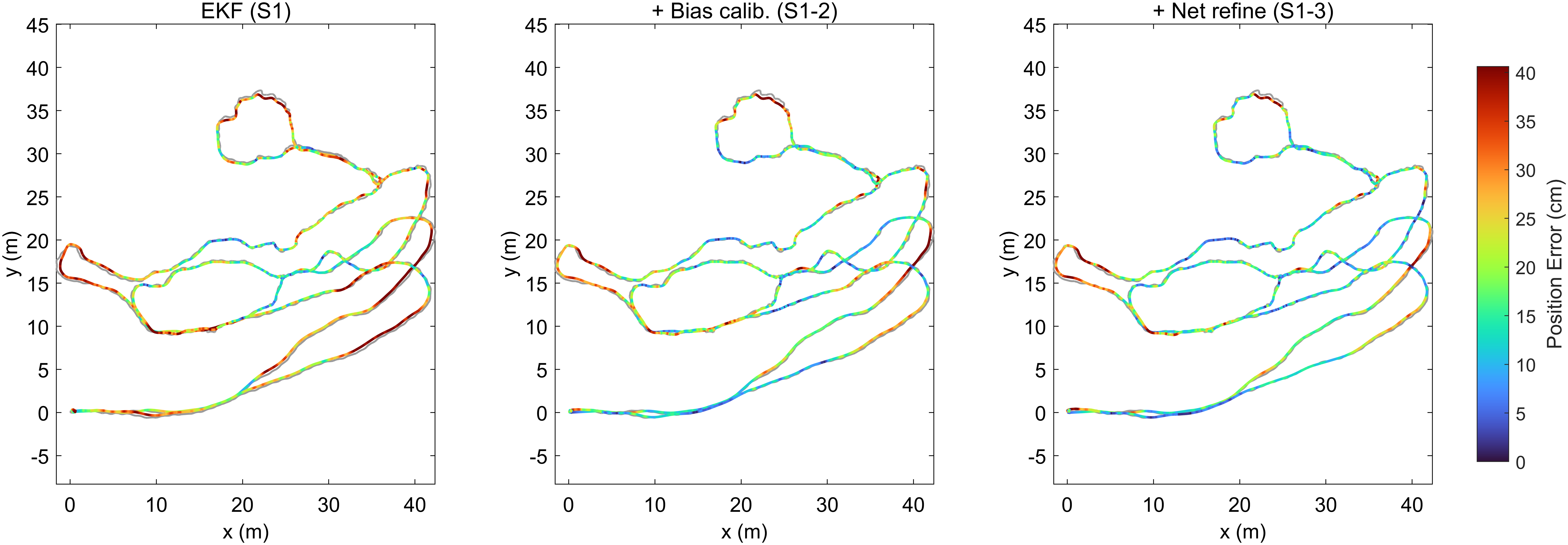}
\caption{Trajectories colored by localization error, against the SLAM reference (gray).}
\label{fig:cmp3}
\end{figure}

\begin{figure}[!t]
\centering
\includegraphics[width=\columnwidth]{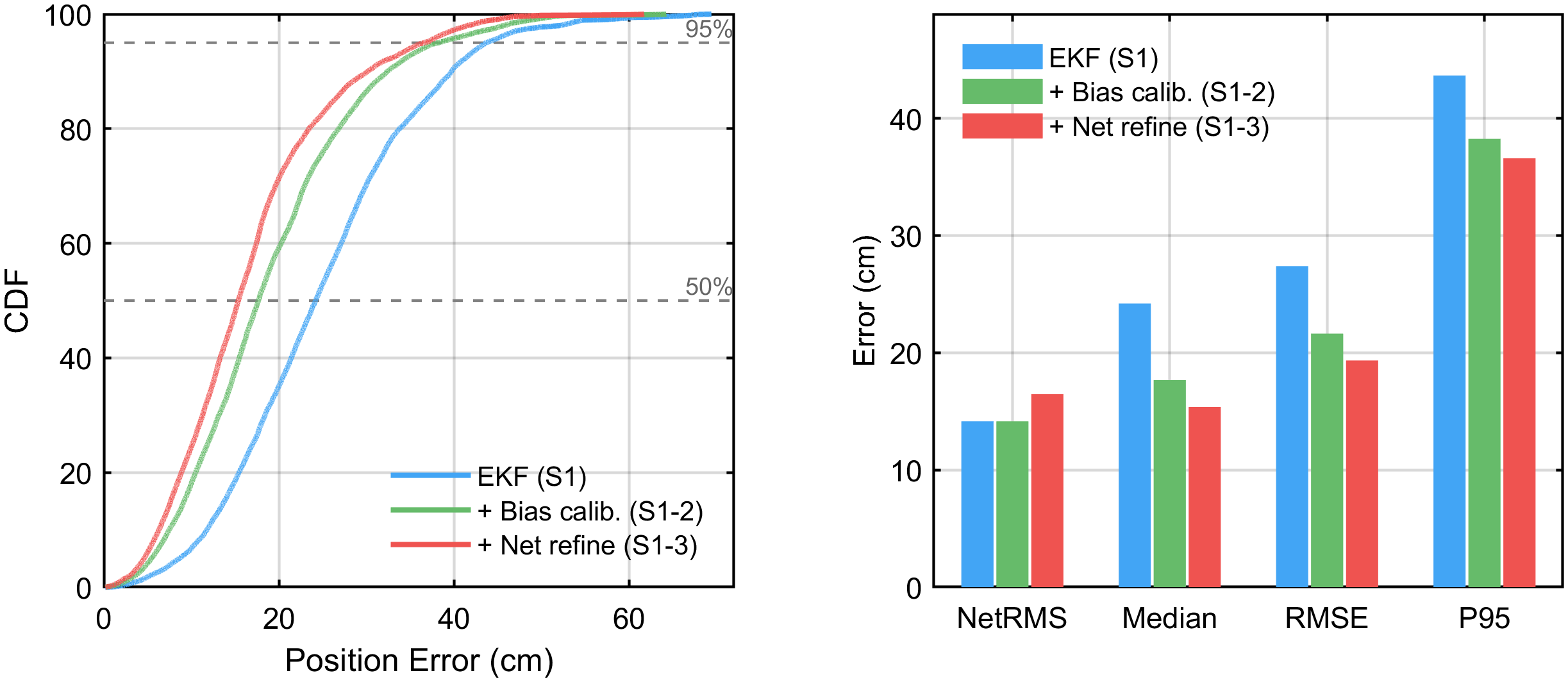}
\caption{Localization error CDF (left) and per-stage error metrics (right).}
\label{fig:cmp4}
\end{figure}

To assess the contribution of each component of ScaleUWB, in this subsection, we conduct an ablation study on the calibration stages and examine how sensitive the final accuracy is to the choice of estimator. Fig.~\ref{fig:cmp3} shows the trajectories. Fig.~\ref{fig:cmp4} and Table~\ref{tab:cmp} show the corresponding localization error and statistical results, respectively. 

As can be seen from the results, the bias calibration contributes most to the system, reducing the median and RMSE from 24.2\,cm and 27.4\,cm to 17.7\,cm and 21.6\,cm, respectively. This is because bias calibration helps to remove the systematic NLoS offset that standalone network geometry cannot absorb. By including the network refinement, the median and RMSE are further reduced to 15.4\,cm and 19.3\,cm. Based on these results, we can conclude: 1) systematically modeling the T-row ranging bias of each individual anchor rather than relying on a more powerful filter or a computationally intensive optimization strategy is indeed the dominant contributor to accuracy improvement, and 2) network refinement primarily serves as a supplementary enhancement and can be omitted in computationally constrained scenarios.  

In addition, two further points are worth noting. One is that UWB ranging measurements cannot recover the absolute scale of the map by themselves. This is because the distances in both the A-row and T-row measurements are scaled proportionally by the same unknown factor, allowing the network to remain internally consistent at any arbitrary scale. Consequently, this scale factor remains unidentifiable. An effective method is to introduce one externally known baseline to eliminate such degree of freedom, further improving the system performance. This indicates that part of the remaining error originates from scale bias rather than purely from ranging noise. The other is that the system is insensitive to the selection of estimator, which is not surprising since after calibration, the remaining residual errors are primarily determined by network geometry and NLoS effects, rather than by the filtering mechanism itself. 

\begin{table}[!t]
\centering
\caption{Statistical results of the staged calibration, unit in [cm].}
\label{tab:cmp2}
\setlength{\tabcolsep}{6pt}          
\renewcommand{\arraystretch}{1.25}   
\small                               
\begin{tabular}{lcccc}               
\hline
\rule{0pt}{12pt}\multirow{1}{*}{Stages} & Net-RMS & Median & RMSE & P95\\
\hline
EKF-RTS (S1)            & 14.2 & 24.2 & 27.4 & 43.7\\
+ Bias calib. (S1-2)     & 14.2 & 17.7 & 21.6 & 38.2\\
+ Network refine (S1-3)  & \textbf{16.5} & \textbf{15.4} & \textbf{19.3} & \textbf{36.6}\\
\hline
\end{tabular}
\end{table}

\begin{figure}[!t]
\centering
\includegraphics[width=\columnwidth]{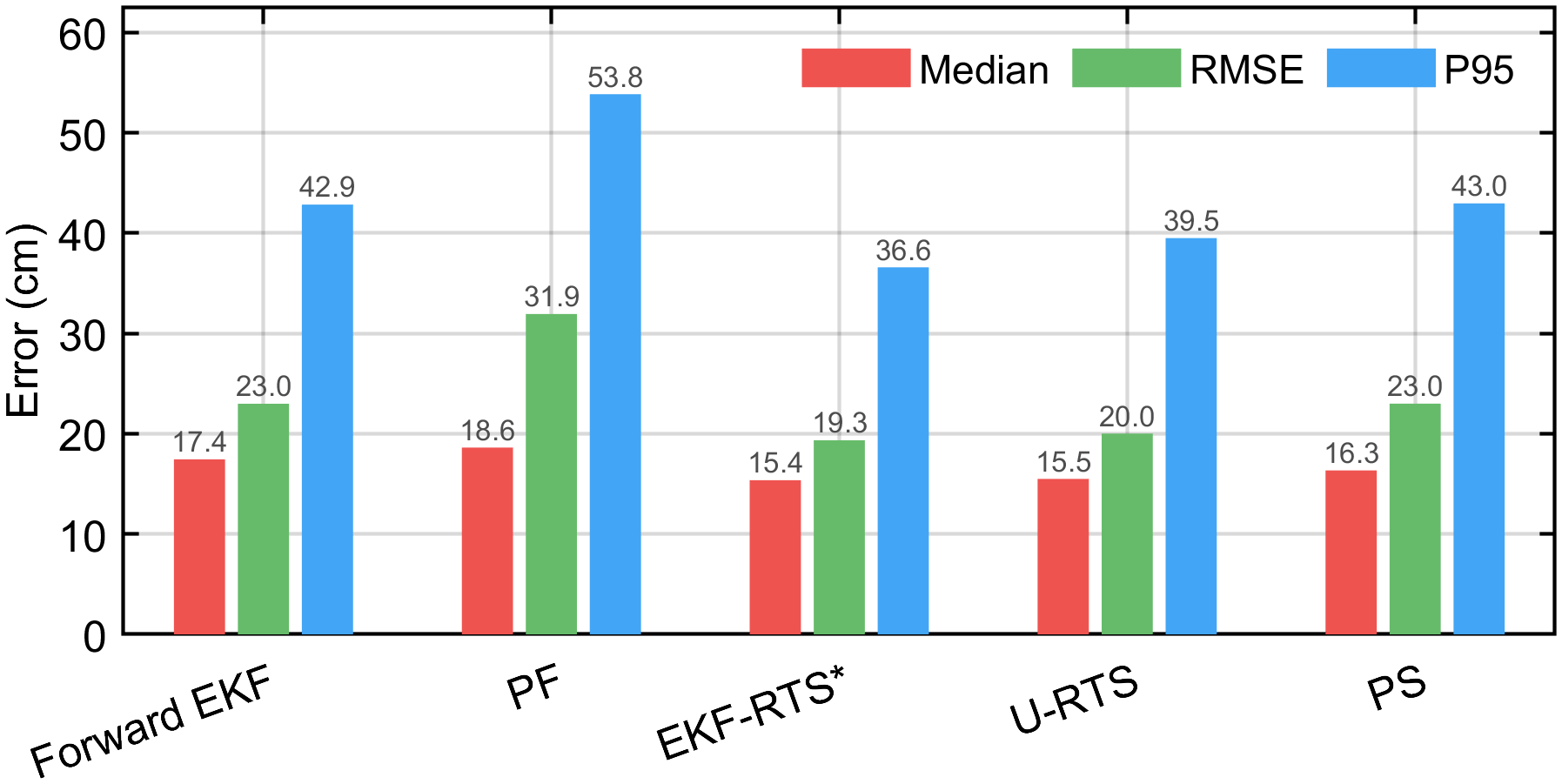}
\caption{Performance comparison of different estimators.}
\label{fig:cmp5}
\end{figure}

Furthermore, we compare five different estimators, namely forward EKF, particle filtering, EKF-RTS, unscented RTS, and particle smoothing~\cite{sarkka2013bayesian}. Factor graph smoothing with Huber/DCS robust kernels is another popular estimator used for UWB positioning~\cite{hu2024,nguyen2025cc}. However, it fails to reach a comparable accuracy based on our range-only dataset, and is therefore omitted from the comparison. Fig.~\ref{fig:cmp5} shows the corresponding localization error and a summary of statistics. It can be seen from the figure that all the five estimators achieve a median error of approximately 15 cm, with virtually no difference among them. For this reason, we ultimately select EKF-RTS as the final estimator due to its lowest computational cost. Overall, we can conclude that the performance of ScaleUWB is primarily determined by system observability and ranging measurement quality, rather than estimator complexity. This finding also offers valuable insights for the design and optimization of other range-only positioning systems. 

\section{Conclusion}\label{sec:concl}

In this paper, we presented ScaleUWB, a pure-UWB framework that jointly self-calibrates an anchor network and localizes a tag in a GNSS-denied forest environment, without any prior anchor surveying, external infrastructure, or manual setup. ScaleUWB mainly consists of three components: 1) a time-division signal schedule that discovers anchors and localizes the tag within a bounded, low-power budget; 2) an incremental anchor discovery with online calibration that grows the network using cross-validation gating and Huber-robust filtering to suppress error propagation; and 3) a Huber-robust EKF-RTS-based localization module that tracks the tag on the calibrated network. A staged offline self-calibration further removes the per-anchor range bias and residual coordinate error, which is the dominant source of accuracy improvement. Validated against a FARO Orbis backpack LiDAR-SLAM reference, ScaleUWB achieves a median error of 15.4\,cm and an RMSE of 19.3\,cm in a real-world forest environment. Notably, the true accuracy of ScaleUWB may be slightly better than measured, because the LiDAR-SLAM reference  itself has centimeter-level local uncertainty, so the reported results reflect the combined error of both ScaleUWB and the reference. 

Compared with geometric refinement and the estimator, the per-anchor range bias calibration contributes the most to the system performance, which indicates that the error primarily originates from the systematic NLoS ranging bias rather than the network geometry or the estimator. We also note that the residual scale bias remains in the UWB ranges, which can be removed by a single external baseline. Additionally, since the evaluation relies on a single freely walked trajectory at one forest site with sixteen anchors, further validation across more sites, larger anchor networks, and repeated runs is needed to fully confirm the performance of the proposed method.

In future work, we plan to model the NLoS errors more carefully and to combine UWB measurements with other sensors, e.g., an IMU, to achieve high-precision tag localization through sensor fusion. This would especially help reduce the large errors at the edge of the network, where poor geometry dominates, and recover the map scale without an external baseline.

\ifblind
\section*{Acknowledgments}
***
\else
\section*{Acknowledgments}
This work was supported by the fund granted by the Research Council of Finland (RCF) through the Academy Research Fellowship project EATP4Plots (No.368564).
\fi

\bibliographystyle{IEEEtran}
\bibliography{bibliography}

\end{document}